\documentclass[pdflatex,sn-mathphys-num,iicol]{sn-jnl}
\usepackage{graphicx}
\usepackage{amsmath,amssymb}
\usepackage{booktabs}
\usepackage[version=4]{mhchem}
\graphicspath{{figs/}}
\newcommand{\numAboveMax}{8}
\newcommand{\numAboveMin}{6}

\newcommand{\numBelowMax}{3.3}
\newcommand{\numBelowMin}{0.9}

\newcommand{\numBroadMaxMax}{9.1}
\newcommand{\numBroadMaxMin}{7.8}
\newcommand{\numC}{37.5}
\newcommand{\numCIspan}{11}

\newcommand{\numCcv}{6}

\newcommand{\numCommonMax}{1.35}
\newcommand{\numCommonMin}{1.27}
\newcommand{\numCsd}{2.2}

\newcommand{\numCtaub}{24}
\newcommand{\numDRate}{2}
\newcommand{\numDThick}{1}
\newcommand{\numEarlyCV}{12}
\newcommand{\numEarlyMax}{70}
\newcommand{\numEarlyMin}{46}
\newcommand{\numExp}{\ensuremath{-1.29}}
\newcommand{\numExpHi}{\ensuremath{-0.97}}

\newcommand{\numExpLo}{\ensuremath{-1.86}}

\newcommand{\numExpPeak}{\ensuremath{-1.31}}

\newcommand{\numFacHom}{1.13}

\newcommand{\numFacMax}{2.44}

\newcommand{\numFacMin}{1.53}

\newcommand{\numFigFive}{24}
\newcommand{\numFigHardMax}{15}
\newcommand{\numFigHardMin}{13}
\newcommand{\numFigHomH}{12}
\newcommand{\numFigHomS}{14}
\newcommand{\numFigOffH}{3}
\newcommand{\numFigOffS}{6}
\newcommand{\numFigTwenty}{30}
\newcommand{\numFigTwo}{20}
\newcommand{\numFracMax}{74}
\newcommand{\numFracMin}{67}
\newcommand{\numGfac}{1.19}

\newcommand{\numHardPeakStrain}{6.4}

\newcommand{\numLamNullN}{32}

\newcommand{\numLamNullV}{1.14}
\newcommand{\numLamNullVSd}{0.10}

\newcommand{\numLamRatioMain}{1.13}

\newcommand{\numLamWhardOne}{17.3}
\newcommand{\numLamWhardTwo}{22.3}
\newcommand{\numLamWhardTwoFar}{37.9}
\newcommand{\numLamWhardTwoMain}{19.5}
\newcommand{\numLamWsoft}{31.1}

\newcommand{\numLateCV}{6}
\newcommand{\numLateMax}{41}
\newcommand{\numLateMin}{33}
\newcommand{\numLevelMax}{3}
\newcommand{\numLooMax}{13}

\newcommand{\numLooMean}{4.8}

\newcommand{\numNcond}{11}

\newcommand{\numNuMax}{0.44}
\newcommand{\numNuMin}{0.40}
\newcommand{\numOffHardMax}{5.3}
\newcommand{\numOffHardMin}{0.8}

\newcommand{\numOffSoftMax}{9.0}
\newcommand{\numOffSoftMin}{2.0}
\newcommand{\numPEFive}{\ensuremath{-4.394}}
\newcommand{\numPETen}{\ensuremath{-4.389}}
\newcommand{\numPETenAnn}{\ensuremath{-4.406}}
\newcommand{\numPeakRaise}{2}
\newcommand{\numRFifteen}{3}
\newcommand{\numRFive}{3}
\newcommand{\numRFour}{3}
\newcommand{\numRHom}{6}
\newcommand{\numRSeven}{4}
\newcommand{\numRTen}{4}
\newcommand{\numRTenAnn}{3}
\newcommand{\numRTenRate}{8}
\newcommand{\numRTenThick}{8}
\newcommand{\numRThree}{3}
\newcommand{\numRTwenty}{3}
\newcommand{\numRTwo}{4}
\newcommand{\numRateTone}{100}
\newcommand{\numRateTzero}{50}
\newcommand{\numRhoHom}{1.02}
\newcommand{\numRhoMax}{1.03}
\newcommand{\numRhoMin}{1.00}
\newcommand{\numRhoTHi}{1.06}
\newcommand{\numRhoTLo}{0.95}
\newcommand{\numRhoTStart}{16}
\newcommand{\numRunsFifteen}{16}
\newcommand{\numRunsFive}{16}
\newcommand{\numRunsFour}{16}
\newcommand{\numRunsHom}{32}
\newcommand{\numRunsSeven}{20}
\newcommand{\numRunsTen}{24}
\newcommand{\numRunsTenAnn}{12}
\newcommand{\numRunsTenRate}{32}
\newcommand{\numRunsTenThick}{32}
\newcommand{\numRunsThree}{16}
\newcommand{\numRunsTwenty}{12}
\newcommand{\numRunsTwo}{20}
\newcommand{\numSDbetween}{2.0}
\newcommand{\numSigHomEarly}{2.5}
\newcommand{\numSigHomLate}{1.7}
\newcommand{\numSigRangeHi}{1.91}
\newcommand{\numSigRangeLo}{1.45}
\newcommand{\numSigSoftMax}{1.59}
\newcommand{\numSigSoftMin}{1.45}
\newcommand{\numSigSoftTwo}{1.66}
\newcommand{\numSigTwoEarly}{2.2}
\newcommand{\numSlipRateHi}{13.1}
\newcommand{\numSlipRateLo}{11.0}
\newcommand{\numSlipRateTwo}{27}

\newcommand{\numTauDiff}{49}
\newcommand{\numTauFac}{1.5}
\newcommand{\numTauFifteen}{1.29}
\newcommand{\numTauFive}{1.49}
\newcommand{\numTauFour}{1.58}
\newcommand{\numTauHardPeak}{2.06}
\newcommand{\numTauHom}{2.06}
\newcommand{\numTauSeven}{1.38}
\newcommand{\numTauTen}{1.32}
\newcommand{\numTauTenAnn}{1.52}
\newcommand{\numTauTenRate}{1.35}
\newcommand{\numTauTenThick}{1.32}
\newcommand{\numTauThree}{1.71}
\newcommand{\numTauTwenty}{1.25}
\newcommand{\numTauTwo}{1.87}
\newcommand{\numTaub}{1.56}
\newcommand{\numTaubSd}{0.03}

\newcommand{\numTwA}{130}
\newcommand{\numTwB}{146}
\newcommand{\numTwC}{162}
\newcommand{\numTwRunMax}{180}
\newcommand{\numTwRunMin}{120}
\newcommand{\numWFifteen}{29.3}
\newcommand{\numWFive}{24.0}
\newcommand{\numWFour}{21.2}
\newcommand{\numWGcv}{13}
\newcommand{\numWHom}{14.0}
\newcommand{\numWSeven}{27.1}
\newcommand{\numWTen}{30.1}
\newcommand{\numWTenAnn}{24.4}
\newcommand{\numWTenRate}{29.9}
\newcommand{\numWTenThick}{30.3}
\newcommand{\numWThree}{20.2}
\newcommand{\numWTwenty}{30.4}
\newcommand{\numWTwo}{20.2}
\newcommand{\numWfac}{1.5}
\newcommand{\numWhAll}{13.1}

\newcommand{\numWhFifteen}{12.1}
\newcommand{\numWhFive}{12.8}
\newcommand{\numWhFour}{10.9}
\newcommand{\numWhHom}{12.4}
\newcommand{\numWhMax}{16}

\newcommand{\numWhMin}{10}

\newcommand{\numWhSeven}{11.9}
\newcommand{\numWhTen}{12.4}
\newcommand{\numWhTenAnn}{12.4}
\newcommand{\numWhTenRate}{15.8}
\newcommand{\numWhTenThick}{12.9}
\newcommand{\numWhThree}{12.1}
\newcommand{\numWhTwenty}{14.0}
\newcommand{\numWhTwo}{13.2}

\newcommand{\numWsdFifteen}{1.4}
\newcommand{\numWsdFive}{2.4}
\newcommand{\numWsdFour}{0.6}
\newcommand{\numWsdHom}{0.7}
\newcommand{\numWsdSeven}{2.6}
\newcommand{\numWsdTen}{3.3}
\newcommand{\numWsdTenAnn}{1.8}
\newcommand{\numWsdTenRate}{1.3}
\newcommand{\numWsdTenThick}{1.3}
\newcommand{\numWsdThree}{2.7}
\newcommand{\numWsdTwenty}{2.0}
\newcommand{\numWsdTwo}{2.4}
\newcommand{\numWtauFifteen}{37.9}
\newcommand{\numWtauFive}{35.8}
\newcommand{\numWtauFour}{33.5}
\newcommand{\numWtauSeven}{37.3}
\newcommand{\numWtauTen}{39.7}
\newcommand{\numWtauTenAnn}{37.1}
\newcommand{\numWtauTenRate}{40.3}
\newcommand{\numWtauTenThick}{40.0}
\newcommand{\numWtauThree}{34.6}
\newcommand{\numWtauTwenty}{38.0}
\newcommand{\numWtauTwo}{37.8}

\newcommand{\numXiMax}{9}

\begin{document}

\title[Inverse scaling of shear band width with yield stress]{Inverse scaling of shear band width with yield stress in metallic glass composites}

\author*[1,2]{\fnm{Rong-Hao} \sur{Shi}}\email{smartsrh@hnas.ac.cn}
\author[2,3]{\fnm{J\"{u}rgen} \sur{Eckert}}
\author*[2,4]{\fnm{Daniel} \sur{\c{S}opu}}\email{daniel.sopu@oeaw.ac.at}
\affil*[1]{\orgdiv{Henan Key Laboratory of Advanced Conductor Materials, Institute of Materials}, \orgname{Henan Academy of Sciences}, \orgaddress{\city{Zhengzhou}, \postcode{450001}, \country{China}}}
\affil[2]{\orgname{Erich Schmid Institute of Materials Science, Austrian Academy of Sciences}, \orgaddress{\city{Leoben}, \postcode{8700}, \country{Austria}}}
\affil[3]{\orgdiv{Department of Materials Science, Chair of Materials Physics}, \orgname{Montanuniversit\"{a}t Leoben}, \orgaddress{\city{Leoben}, \postcode{8700}, \country{Austria}}}
\affil[4]{\orgdiv{Materials Modelling, Institute of Materials Science}, \orgname{Technical University of Darmstadt}, \orgaddress{\city{Darmstadt}, \postcode{64287}, \country{Germany}}}

\abstract{Shear bands (SBs) change width as they propagate between glassy regions with different mechanical properties, but the glass property governing this change remains unclear.
Here, molecular dynamics simulations of Cu\textsubscript{64}Zr\textsubscript{36} composites show that the SB width scales approximately inversely with the yield stress of the glass that the SB enters.
After crossing from a hard into a soft glass, the SB first spreads into a diffuse zone before localizing into a single SB, even when the soft glass flows homogeneously under separate loading.
Annealing raises the yield stress without changing the shear modulus, and the SB width follows the yield stress.
A four-layer laminate provides further support for this relation.
As the SB crosses successive layers, it widens in the soft glass and narrows again in the next hard glass.
The SB carries the same slip and nearly the same resolved shear stress on both sides of the interface.
A continuum picture in which every SB exerts the same load per unit length provides a possible explanation for the inverse scaling.
These results identify the yield stress of the surrounding glass as a potential parameter for controlling SB width in metallic glass composites.}


\maketitle

\section{Introduction}\label{sec:intro}

Metallic glasses (MGs) deform at room temperature via shear bands (SBs), thin zones in which plastic strain concentrates while the surrounding glass stays elastic \cite{Schuh2007,Greer2013}.
Within an SB, plastic flow occurs through localized atomic rearrangements involving a few tens of atoms, commonly described as shear transformation zones (STZs) \cite{Spaepen1977,Argon1979,Falk1998}.
STZs occur preferentially in soft zones that can be identified from the local stiffness of the undeformed glass \cite{ShiRH2020,ShiRH2023b,Bian2026}.
STZs also involve coupled shear, dilatation, and local rotation \cite{ShiRH2023a}.
An SB forms when STZs organize along a plane \cite{Shi2005,Cao2009,Hufnagel2016}, linked by vortex-like rotational flow \cite{Sopu2017,Sopu2023,ShiRH2026}.
The SB width sets how strongly the plastic strain concentrates.
For a given amount of slip, a wider SB accommodates the deformation at a lower local strain.
Controlling the SB width is therefore one possible route to improving the ductility of MGs \cite{Greer2013,Kosiba2019}.

This link between SB width and ductility motivates the use of structural heterogeneity, including composites made of two glassy phases.
Soft regions or second glassy phases deflect or interrupt the propagation of a single SB and distribute the deformation among multiple SBs or across a broader region \cite{Scudino2011,Scudino2018,Albe2013,Adjaoud2018,Kosiba2019,Peng2019,Tang2022}, in analogy with crystalline dendrites in MG matrix composites \cite{Hofmann2008}.
Molecular dynamics simulations of composites containing hard and soft glassy phases show that an SB formed in the hard phase widens and may multiply on crossing into the soft phase \cite{Sopu2020}.
In composites with soft glass layers a few nanometers thick, the SB instead runs inside a soft layer, initially about as wide as the layer, and broadens slowly \cite{Yao2016}.
Deleting atoms at random is an established way to rejuvenate model glasses \cite{Kosiba2019,Yuan2022b}.
Rejuvenated glasses can support wider SBs than the parent glasses \cite{Kosiba2019}, while sufficiently strong rejuvenation can promote more homogeneous flow \cite{Yuan2022a}.

Experiments typically report SB widths of the order of 10~nm in bulk MGs \cite{Zhang2006,Greer2013}, whereas simulations often find widths of a few nanometers that evolve as slip accumulates \cite{Yao2016,AlixWilliams2018}.
Models of SB width tie the width to an intrinsic length scale of the glass.
Proposed lengths include the size of STZs and the associated free volume \cite{Jiang2009}, the diffusion length of an effective disorder temperature \cite{Manning2007,Manning2009,AlixWilliams2018}, the cooperativity length of a nonlocal fluidity \cite{Bocquet2009,Henann2013}, the gradient length of the plastic flow rule \cite{Aifantis1984}, a length set by the balance of energy dissipation \cite{Deng2025}, and the screening length of elastic interactions by plastic events \cite{Kumar2026}.
These models address SBs that nucleate and grow within a single glass.
For an SB that crosses from one glass into another, the property of the second glass that determines the width of the transmitted SB therefore remains unknown.

In a previous study, a notch in the hard phase of a composite initiated the SB, which was then followed across the interface into the soft phase \cite{Sopu2020}.
Building on that approach, the present study systematically investigates the effect of the soft phase on the width of the transmitted SB.
In Cu$_{64}$Zr$_{36}$ glass composites, the degree of softening is varied through atom deletion and annealing after deletion.
Separate tensile simulations give the yield stress of each soft phase, which is compared with the width of the SB after the crossing.
We also examine the effects of strain rate and sample thickness on the width.
We further compare the slip and the resolved shear stress on both sides of the interface.
We then examine SB propagation through a four-layer laminate, in which the SB passes successively through glassy regions with different yield stresses.
This configuration tests whether the SB width adjusts to the yield stress of each layer as the SB crosses several interfaces.
A continuum picture based on force balance and dimensional analysis relates the SB width to the yield stress (Sect.~\ref{sec:picture}).

\section{Methods}\label{sec:methods}

\begin{figure*}[tp]
\centering
\includegraphics[width=\textwidth]{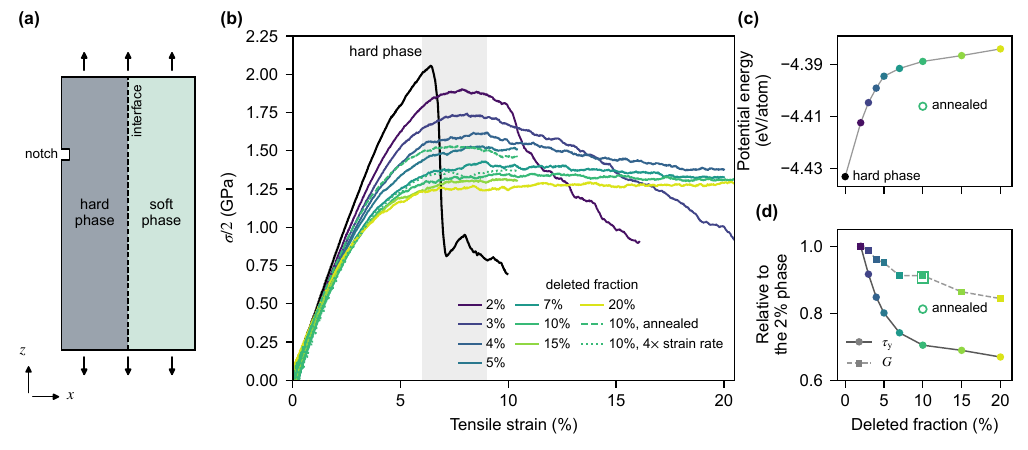}
\caption{Composite sample and properties of the single phases.
(a) The Cu$_{64}$Zr$_{36}$ composite drawn to scale, showing the as-quenched hard phase ($x<0$), the soft phase with randomly deleted atoms ($x>0$), and the notch that nucleates the SB.
(b) Half of the tensile stress, $\sigma/2$, against strain for single-phase slabs of the hard phase (black) and the soft phases (colored by deleted fraction, dashed for the annealed 10\% phase and dotted for the 10\% phase at a fourfold strain rate).
The shading marks the strain interval over which $\tau_{\rm y}$ is averaged.
(c) Potential energy per atom in the soft half of the composites before loading against the deleted fraction, including the hard phase at 0\% (black) and the annealed 10\% phase (open circle).
Error bars show the standard deviation over the samples of each phase.
(d) Yield stress $\tau_{\rm y}$ and shear modulus $G$ of the soft phases relative to the 2\% phase against the deleted fraction.
Open symbols mark the annealed 10\% phase}
\label{fig:model}
\end{figure*}

All simulations use LAMMPS \cite{Thompson2022} with the embedded-atom potential for CuZr of Mendelev et al.\ \cite{Mendelev2007}, a time step of 2~fs, and a temperature of 50~K.
The parent sample is the as-quenched Cu$_{64}$Zr$_{36}$ glass of Ref.~\cite{Sopu2020}, a slab of about 1.5 million atoms measuring 485~\AA\ in $x$, 51~\AA\ in $y$, and 995~\AA\ in $z$ (Fig.~\ref{fig:model}a).
It was quenched from the melt at 1~K/ps and cooled at 0.01~K/ps through the 100~K interval around the glass transition \cite{Sopu2020}.
Periodic boundaries apply in $y$ and $z$, while the surfaces normal to $x$ are free.
A notch on the free surface of the half $x<0$ concentrates the stress and nucleates the SB \cite{Packard2007}.

The composite is prepared following the procedure of Ref.~\cite{Sopu2020}.
A fraction $f$ of the atoms in the half $x>0$ of the relaxed parent sample is deleted at random before a further relaxation of 100~ps at zero stress in $y$ and $z$.
The half $x<0$ keeps the parent glass and forms the hard phase, while the half $x>0$ forms the soft phase.
We locate the interface between the two phases from the step in the potential energy per atom.
In each composite it lies within \numXiMax~\AA\ of $x=0$.
We use $f = 2$, 3, 4, 5, 7, 10, 15, and 20\% and refer to each soft phase by its deleted fraction, for example the 2\% phase.
A homogeneous sample with $f=0$, in which both halves keep the parent glass, serves as the control.
Two variants of the 10\% condition change the preparation of the sample.
In the first, only the soft half is annealed after deletion, at 500~K for 100~ps before cooling back to 50~K.
In the second, the sample thickness along $y$ is doubled by duplicating the parent sample in that direction.

The composites are loaded in tension along $z$ at an engineering strain rate of $4\times10^{7}$~s$^{-1}$ under zero stress in $y$ at 50~K.
A third variant is loaded at four times the standard rate, $1.6\times10^{8}$~s$^{-1}$.
Each condition, that is, each row of Table~\ref{tab:all}, comprises three to eight independent samples differing in the random deletion and in the initial velocities.
For each sample, the loading is restarted four or eight times from a configuration shortly before the SB reaches the interface.
Each of these runs uses new random velocities and continues for 200~ps.
All times are measured from the moment the SB crosses the interface, defined as the frame at which the incremental shear strain summed since the restart on the SB path just beyond the interface first exceeds 0.1 (Online Resource 1, Sect.~S1).

To measure the yield stress of each phase separately, the corresponding half of a composite is cut out before loading, relaxed at zero stress, and loaded alone in tension along $z$ at the strain rate of the composite.
For the variant with doubled thickness, which contains the same 10\% glass, we use the yield stress measured at the standard thickness.

The use of AI tools in this work is described in the Statements and Declarations.

\section{Results}\label{sec:results}

\subsection{Yield stress of the soft phases}\label{sec:flow}

Figure~\ref{fig:model}b compares the tensile response of the single-phase slabs (Sect.~\ref{sec:methods}).
In the hard phase, the stress rises to $\sigma/2 = \numTauHardPeak$~GPa at a strain of \numHardPeakStrain\% and then drops abruptly as an SB forms across the slab.
Deleting atoms lowers the stress at every strain.
The soft phases with 2--4\% of the atoms deleted pass through a broad maximum at \numBroadMaxMin--\numBroadMaxMax\% strain.
At larger strain, the 2\% and 3\% phases soften further as an SB forms in the slab.
In contrast, the soft phases with 7\% or more deleted atoms maintain a nearly constant stress, up to 20\% strain in the 7, 10, and 20\% slabs.

We define the yield stress $\tau_{\rm y}$ of a soft phase as half the tensile stress averaged over strains of 6--9\%.
Half the tensile stress is the shear stress on planes at 45$^\circ$ to the loading axis.
All soft phases yield over this interval (shaded in Fig.~\ref{fig:model}b).
Averaging over the interval suppresses the thermal fluctuations of the stress.
Unlike a peak value, the average is also defined for the phases that flow at a nearly constant stress.
This average lies \numBelowMin\ to \numBelowMax\% below the largest value of $\sigma/2$ reached up to 10\% strain.
In the hard phase, an SB forms at \numHardPeakStrain\% strain and the stress drops within the averaging interval.
We therefore take the yield stress of the hard phase as the peak of $\sigma/2$, \numTauHardPeak~GPa.
The hard phase has the highest yield stress even when the peak is used for every phase.

As in other model glasses of different age and preparation \cite{Rottler2005,Varnik2004,Castellanos2022}, the soft phases that flow homogeneously approach a common stress of \numCommonMin--\numCommonMax~GPa at strains of 15--20\%, whereas $\tau_{\rm y}$ of the 2\% phase exceeds that of the 20\% phase by \numTauDiff\%.
The yield stress therefore characterizes each soft phase at the onset of plastic flow, before large strains reduce the differences between the initial structures.

Along the deletion series, $\tau_{\rm y}$ decreases from \numTauTwo~GPa for 2\% to \numTauTwenty~GPa for 20\% deleted atoms.
Annealing raises the yield stress of the 10\% phase from \numTauTen\ to \numTauTenAnn~GPa, close to the value of the 5\% phase.
Annealing also lowers the potential energy per atom of the 10\% phase before loading from $\numPETen$ to $\numPETenAnn$~eV, between the values of the 2 and 3\% phases and below the $\numPEFive$~eV of the 5\% phase (Fig.~\ref{fig:model}c).
The annealed 10\% phase and the 5\% phase thus have nearly the same yield stress but different potential energies.
A fourfold strain rate raises the yield stress of the 10\% phase slightly, to \numTauTenRate~GPa.
To compare the yield stress with the elastic stiffness of each phase (Sect.~\ref{sec:earlier}), we also determine the shear modulus.
The initial slope $E$ of the tensile stress against strain and the Poisson ratio $\nu$ of the same test give the apparent shear modulus $G = E/[2(1+\nu)]$ of a slab.
In all soft phases, $\nu$ lies between \numNuMin\ and \numNuMax.

\subsection{Widening of the SB across the interface}\label{sec:transfer}

\begin{figure*}[p]
\centering
\includegraphics[width=0.95\textwidth]{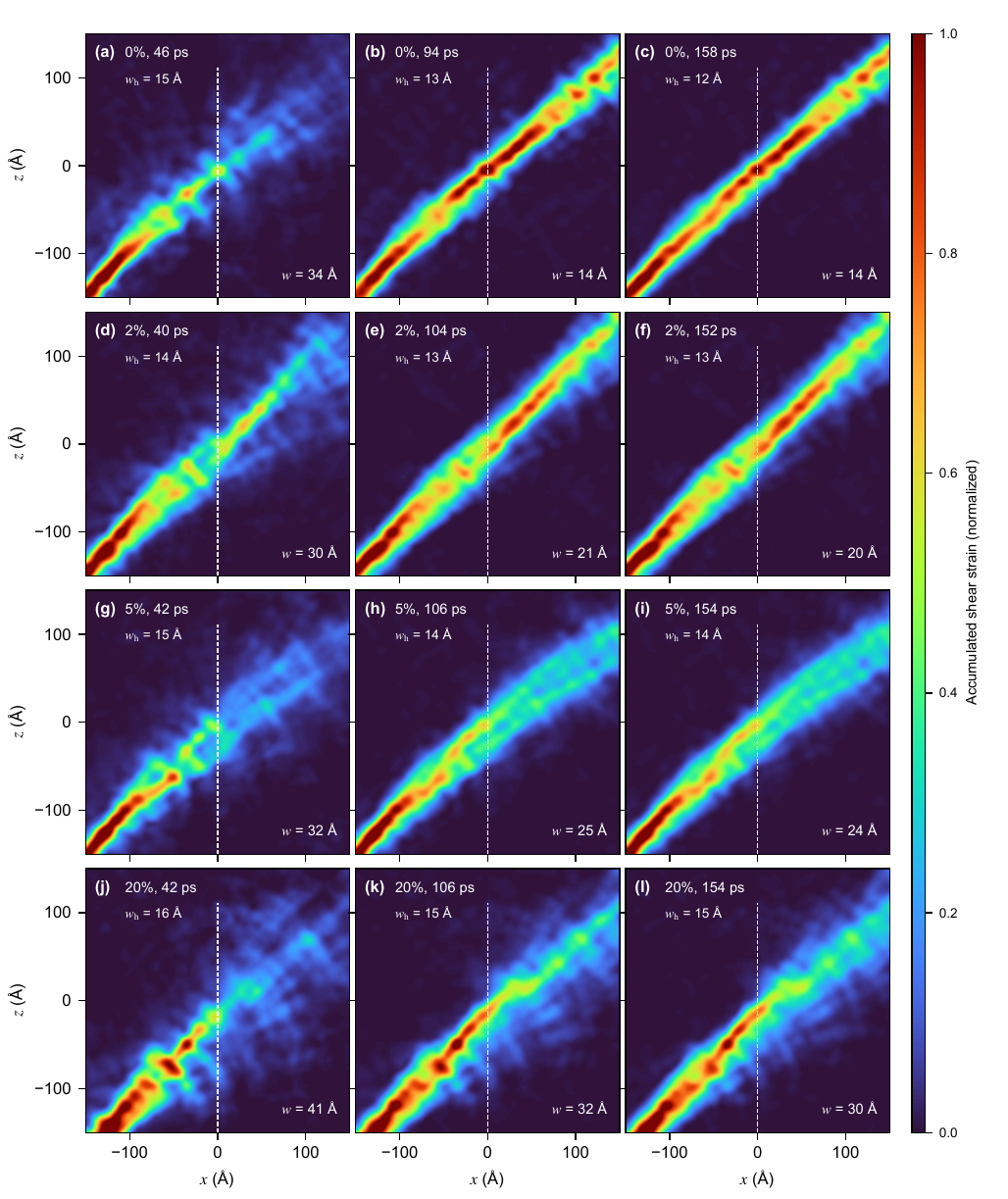}
\caption{An SB crossing the interface (dashed line).
Atomic von Mises shear strain \cite{Shimizu2007} accumulated from the restart up to about 40, 100, and 155~ps after the crossing (columns), for the homogeneous sample (a--c) and the soft phases with 2\% (d--f), 5\% (g--i), and 20\% (j--l) deleted atoms.
The SB width is $w$ in the soft phase and $w_{\rm h}$ in the hard phase (Fig.~\ref{fig:wdef}).
Each row shows the run whose widths lie closest to the mean widths of the condition shown}
\label{fig:maps}
\end{figure*}

\begin{figure*}[tp]
\centering
\includegraphics[width=\textwidth]{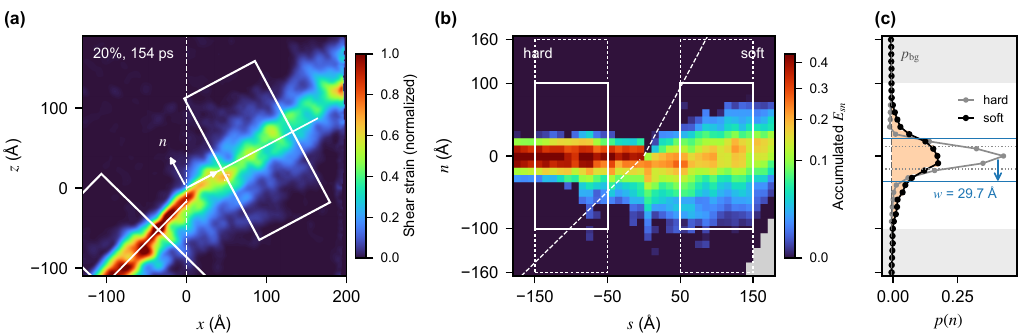}
\caption{Measurement of the SB width on the map of Fig.~\ref{fig:maps}l.
(a) SB axes in the two phases (lines), fitted to the incremental shear of the first 144~ps after the restart, and the segments over which the shear profiles are averaged (boxes).
(b) Accumulated shear strain $E_{sn}$ in the frame of the SB axis of each phase, where the coordinate $s$ runs along the axis and the coordinate $n$ runs across the axis.
Solid boxes mark the measured segments, dashed boxes mark the strips used for the background, and the dashed line marks the interface.
(c) Profiles $p(n)$ of the soft (black) and hard (gray) segments.
Shading marks $q(n)$, the shear above the background $p_{\rm bg}$ (dashed line).
Solid lines mark $n=\bar n\pm w$ for the soft phase (Eq.~\ref{eq:width}).
Dotted lines mark $\bar n\pm w_{\rm h}$ about the center of the hard profile.
In this run $\bar n$ lies \numFigOffS~\AA\ (soft) and \numFigOffH~\AA\ (hard) from the axis}
\label{fig:wdef}
\end{figure*}

In every sample the SB nucleates at the notch, runs through the hard phase at about 45$^\circ$ to the loading axis, and crosses the interface into the soft phase.
Figure~\ref{fig:maps} shows the shear strain accumulated from the restart up to about 40, 100, and 155~ps after the crossing and gives the SB width in each phase (Fig.~\ref{fig:wdef}).
In the homogeneous sample the SB continues across $x=0$.
In the run shown, the SB is \numFigHomH~\AA\ wide before and \numFigHomS~\AA\ wide beyond $x=0$ (Fig.~\ref{fig:maps}c).
On crossing into the soft phases, the SB spreads into a diffuse zone with several branches (Fig.~\ref{fig:maps}d,g,j).
As slip accumulates, the strain in the soft phase concentrates into a single SB that remains wider than the SB in the hard phase (Fig.~\ref{fig:maps}f,i,l).
At the latest time, the SB widths in the runs shown are \numFigTwo, \numFigFive, and \numFigTwenty~\AA\ in the 2, 5, and 20\% phases, compared with \numFigHardMin\ to \numFigHardMax~\AA\ in the hard phase (Fig.~\ref{fig:maps}f,i,l).

To quantify the widening, Fig.~\ref{fig:wdef} illustrates the measurement of the SB width on the map of Fig.~\ref{fig:maps}l.
In each run and phase, the SB axis is a straight line fitted to the position of maximum shear in each 5~\AA\ column of a grid in the $x$--$z$ plane, using the columns 30 to 150~\AA\ from the interface in $x$.
For this fit, the incremental atomic shear strain between frames 4~ps apart (cutoff 5~\AA) is binned at the current atomic positions and summed over the first 144~ps after the restart (Online Resource 1, Sect.~S1 and Fig.~S1).
The coordinate $s$ runs along each axis from the interface, while $n$ runs across the axis (Fig.~\ref{fig:wdef}a).
In the frame of the SB, the atomic shear strain $E_{sn}$ is computed with OVITO \cite{Stukowski2010} within a cutoff radius of 10~\AA\ and accumulated from the restart (Fig.~\ref{fig:wdef}b).
Measured from the restart, shortly before the SB reaches the interface, the accumulated strain contains all slip that the SB carries across the interface in the run.

The shear profile across the SB, $p(n)$, is averaged along the SB between 50 and 150~\AA\ from the interface in each phase, a segment away from both the interface and the free surface of the sample.
Far from the SB, at $100 < |n| \le 160$~\AA, the median of $p(n)$ gives the background $p_{\rm bg}$, the nearly uniform strain of the surrounding glass.
After subtraction of $p_{\rm bg}$, the SB width $w$ is the root-mean-square distance from the center $\bar n$ of the profile (Fig.~\ref{fig:wdef}c),
\begin{equation}
w^2 = \frac{\sum_n (n-\bar n)^2\, q(n)}{\sum_n q(n)}, \quad \bar n = \frac{\sum_n n\, q(n)}{\sum_n q(n)},
\label{eq:width}
\end{equation}
where $q(n) = \max\left[p(n) - p_{\rm bg},\, 0\right]$ is the shear above the background and the sums run over $|n| \le 100$~\AA.
With the background subtracted, $w$ measures only the strain carried by the SB.
Without the subtraction, the uniform strain of the surrounding glass would raise $w$ by an amount set by the range of the sums.
Measured about $\bar n$, the width excludes the offset between the fitted axis and the center of the SB.
The mean offset of each composite condition lies between \numOffSoftMin\ and \numOffSoftMax~\AA\ in the soft phase and between \numOffHardMin\ and \numOffHardMax~\AA\ in the hard phase (Online Resource 1, Sect.~S2 and Table~S1).
The inverse relation reported in Sect.~\ref{sec:law}, as well as the widening in the soft phase, is also observed when the width is measured relative to the SB axis (Online Resource 1, Sect.~S3).

Shortly after the crossing, the accumulated strain beyond the interface still contains the diffuse zone ahead of the advancing SB, which gives a large width in every sample, the homogeneous one included (Fig.~\ref{fig:maps}a,d,g,j).
As slip in the SB grows, the SB dominates the accumulated strain and the width approaches a constant value about 100~ps after the crossing (Fig.~\ref{fig:law}b).
For each run, the SB width is the mean over three frames between about \numTwRunMin\ and \numTwRunMax~ps after the crossing.
Over this interval the width changes by less than \numLevelMax\% in every condition.
In these frames \numFracMin\ to \numFracMax\% of $q(n)$ lies within $w$ of $\bar n$ in every composite condition and in both phases.
The runs of one sample share the initial structure and differ only in the random velocities.
The median over these runs gives the width of the sample, and the mean over the independent samples of a condition gives the width of the condition.

In the same frames the SB in the hard phase has a width of \numWhMin\ to \numWhMax~\AA\ in all composites (Table~\ref{tab:all}).
In the soft phase, the SB is \numFacMin\ to \numFacMax\ times wider, by a factor that grows as the yield stress of the soft phase decreases.
In the homogeneous sample, in which both halves are hard glass, the factor between the mean widths beyond and before $x=0$ is \numFacHom.
The larger widening in the composites therefore comes from the soft phase.

\subsection{SB width set by the yield stress of the soft phase}\label{sec:law}

\begin{figure*}[tp]
\centering
\includegraphics[width=\textwidth]{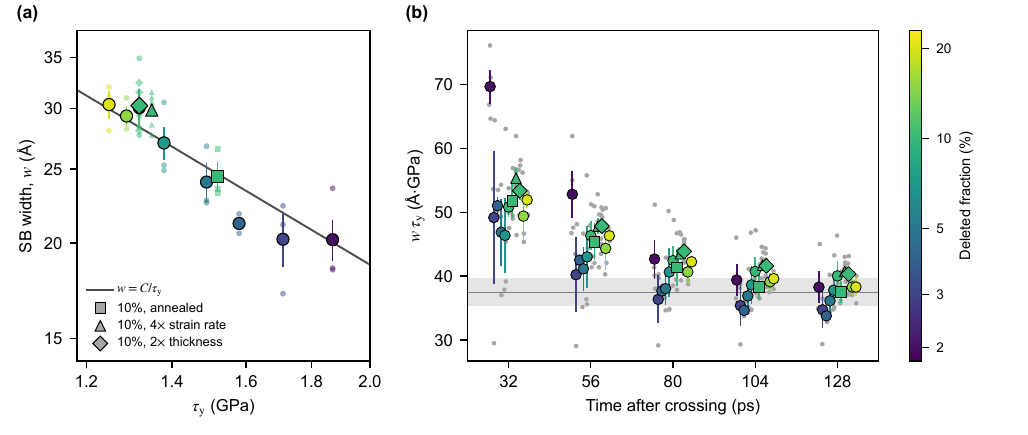}
\caption{SB width set by the yield stress of the soft phase.
(a) SB width $w$ against yield stress $\tau_{\rm y}$ on logarithmic axes for single samples (small symbols) and for the mean over the samples of each condition (large symbols), together with the line $w=C/\tau_{\rm y}$.
(b) Product $w\,\tau_{\rm y}$ against time after the crossing for single samples (gray dots) and for the mean of each condition (colored symbols).
The colored symbols at each time are drawn side by side to keep each condition visible.
The shaded stripe spans one standard deviation of $w\,\tau_{\rm y}$ over the conditions on each side of the horizontal line at the mean $C$.
Error bars show the standard error of each mean}
\label{fig:law}
\end{figure*}

Table~\ref{tab:all} lists the SB width $w$ in the soft phase for all conditions.
Along the deletion series, $w$ grows from \numWTwo--\numWFour~\AA\ for 2--4\% deleted atoms to \numWFifteen--\numWTwenty~\AA\ for 10--20\%.
Across the \numNcond\ soft phase conditions, the product $w\,\tau_{\rm y}$ has a mean of $C = \numC$~\AA$\cdot$GPa and a standard deviation of \numCsd~\AA$\cdot$GPa, or \numCcv\% of the mean.
Figure~\ref{fig:law}a shows the SB width against $\tau_{\rm y}$ together with the line $w = C/\tau_{\rm y}$.
A power law fit to the soft phase samples in logarithmic coordinates gives an exponent of \numExp.
Its 95\% interval, obtained by resampling conditions and samples, extends from \numExpLo\ to \numExpHi\ and is consistent with $-1$, the exponent of an inverse relation.
Together with the small variation of $w\,\tau_{\rm y}$ (\numCcv\%), this shows that the SB width scales approximately inversely with $\tau_{\rm y}$.
If $C$ is taken as the mean over any ten soft phase conditions, $w = C/\tau_{\rm y}$ predicts the width of the remaining condition with a mean deviation of \numLooMean\% and a largest deviation of \numLooMax\%.
Taking the largest value of $\sigma/2$ up to 10\% strain as $\tau_{\rm y}$, instead of the average over 6--9\%, raises $w\,\tau_{\rm y}$ by about \numPeakRaise\% on average and leaves the relation nearly unchanged, with an exponent of \numExpPeak.

The three variants of the 10\% condition (annealed soft phase, fourfold strain rate, and doubled thickness) test the relation at a fixed deleted fraction.
Annealing raises $\tau_{\rm y}$ of the 10\% phase to the value of the 5\% phase and reduces the SB width from \numWTen\ to \numWTenAnn~\AA, close to the \numWFive~\AA\ of the 5\% phase.
Relative to the 10\% phase, $w\,\tau_{\rm y}$ changes by $+\numDRate$\% at the fourfold strain rate and by $+\numDThick$\% at the doubled thickness (Table~\ref{tab:all}).
These changes have 95\% intervals of about $\pm\numCIspan$\% from resampling, because the width varies by about \numSDbetween~\AA\ between samples of the same condition.
The 10\% phase and its rate and thickness variants lie \numAboveMin\ to \numAboveMax\% above the line $w = C/\tau_{\rm y}$, comparable to the standard deviation of $w\,\tau_{\rm y}$ over the conditions.
At a fixed deleted fraction the SB width thus follows the yield stress and does not depend on the strain rate or the sample thickness.

\begin{table}[htbp]
\caption{All conditions.
Deleted fraction $f$ and preparation of the soft phase, number of samples $R$, number of runs, yield stress $\tau_{\rm y}$, SB width $w$ in the soft phase (mean and standard deviation over samples), $w\,\tau_{\rm y}$, and SB width $w_{\rm h}$ in the hard phase at the same times.
Both halves of the homogeneous sample are hard phase, for which $\tau_{\rm y}$ is the peak of $\sigma/2$}
\label{tab:all}
\footnotesize
\setlength{\tabcolsep}{2pt}
\begin{tabular}{llrrcccc}
\hline
$f$ & Soft phase & $R$ & Runs & $\tau_{\rm y}$ & $w$ & $w\,\tau_{\rm y}$ & $w_{\rm h}$ \\
(\%) & & & & (GPa) & (\AA) & (\AA$\cdot$GPa) & (\AA) \\
\hline\noalign{\vskip 2pt}
0 & homogeneous & \numRHom & \numRunsHom & \numTauHom & $\numWHom \pm \numWsdHom$ & -- & \numWhHom \\
2 & as deleted & \numRTwo & \numRunsTwo & \numTauTwo & $\numWTwo \pm \numWsdTwo$ & \numWtauTwo & \numWhTwo \\
3 & as deleted & \numRThree & \numRunsThree & \numTauThree & $\numWThree \pm \numWsdThree$ & \numWtauThree & \numWhThree \\
4 & as deleted & \numRFour & \numRunsFour & \numTauFour & $\numWFour \pm \numWsdFour$ & \numWtauFour & \numWhFour \\
5 & as deleted & \numRFive & \numRunsFive & \numTauFive & $\numWFive \pm \numWsdFive$ & \numWtauFive & \numWhFive \\
7 & as deleted & \numRSeven & \numRunsSeven & \numTauSeven & $\numWSeven \pm \numWsdSeven$ & \numWtauSeven & \numWhSeven \\
10 & as deleted & \numRTen & \numRunsTen & \numTauTen & $\numWTen \pm \numWsdTen$ & \numWtauTen & \numWhTen \\
10 & annealed & \numRTenAnn & \numRunsTenAnn & \numTauTenAnn & $\numWTenAnn \pm \numWsdTenAnn$ & \numWtauTenAnn & \numWhTenAnn \\
10 & 4$\times$ rate & \numRTenRate & \numRunsTenRate & \numTauTenRate & $\numWTenRate \pm \numWsdTenRate$ & \numWtauTenRate & \numWhTenRate \\
10 & 2$\times$ thickness & \numRTenThick & \numRunsTenThick & \numTauTenThick & $\numWTenThick \pm \numWsdTenThick$ & \numWtauTenThick & \numWhTenThick \\
15 & as deleted & \numRFifteen & \numRunsFifteen & \numTauFifteen & $\numWFifteen \pm \numWsdFifteen$ & \numWtauFifteen & \numWhFifteen \\
20 & as deleted & \numRTwenty & \numRunsTwenty & \numTauTwenty & $\numWTwenty \pm \numWsdTwenty$ & \numWtauTwenty & \numWhTwenty \\
\hline
\end{tabular}
\end{table}

Figure~\ref{fig:law}b shows how $w\,\tau_{\rm y}$ evolves after the crossing.
Shortly after the crossing, $w\,\tau_{\rm y}$ spreads widely among the conditions.
At that time the accumulated strain still contains a diffuse zone of similar extent in every soft phase, while the yield stresses differ.
As the SB comes to dominate the accumulated strain, the values gather around $C$ and stay there to the end of the runs.
At 32~ps after the crossing the condition means of $w\,\tau_{\rm y}$ range from \numEarlyMin\ to \numEarlyMax~\AA$\cdot$GPa, a standard deviation of \numEarlyCV\% over the conditions.
From 120~ps on the condition means lie between \numLateMin\ and \numLateMax~\AA$\cdot$GPa, with a standard deviation over the conditions of at most \numLateCV\% at each time.

\subsection{Continuity of slip and stress across the interface}\label{sec:stress}

\begin{figure}[htbp]
\centering
\includegraphics[width=\columnwidth]{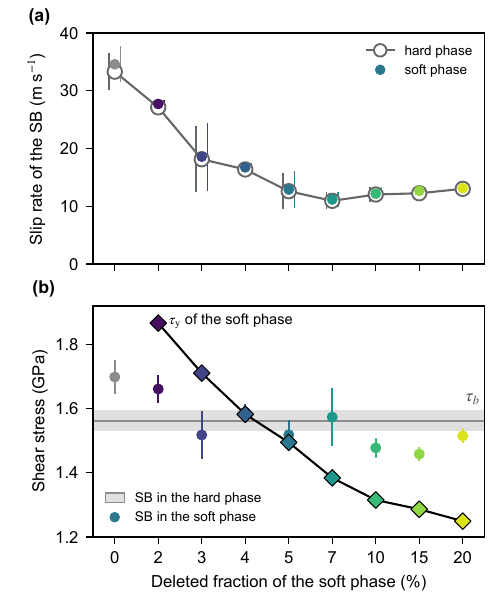}
\caption{Slip and stress across the interface.
(a) Slip rate of the SB in the hard phase (open circles) and in the soft phase (dots), from about \numRateTzero\ to \numRateTone~ps after the crossing.
(b) Resolved shear stress on the SB 72~ps after the crossing in the soft phase (dots), yield stress of the soft phase (diamonds), and stress on the SB in the hard phase, $\tau_b$ (gray stripe spanning one standard deviation on each side of the mean).
At 0\% both halves of the sample are hard phase.
Error bars show the standard error of the mean over samples}
\label{fig:mech}
\end{figure}

The slip carried by the SB is the jump in the component along the SB axis of the nonaffine displacement, the displacement with the uniform deformation of the sample removed, between $n = -150$ and 150~\AA, far enough from the axis to include the whole SB (Fig.~\ref{fig:wdef}b,c).
In each phase the slip is averaged over the same segment along the SB as the widths $w$ and $w_{\rm h}$, 50 to 150~\AA\ from the interface (Fig.~\ref{fig:wdef}a).
The slip rate is the slip from about \numRateTzero\ to \numRateTone~ps after the crossing divided by the elapsed time.
Figure~\ref{fig:mech}a compares the slip rates of the SB in the hard and in the soft phase across the deletion series.
The slip rate falls from \numSlipRateTwo~m\,s$^{-1}$ for the 2\% phase to \numSlipRateLo--\numSlipRateHi~m\,s$^{-1}$ for 5--20\% deleted atoms, while each composite has the same slip rate on both sides of the interface.
For each run, the ratio of the slip in the soft phase to that in the hard phase is computed from the slip accumulated since the restart, at three frames that lie on average \numTwA, \numTwB, and \numTwC~ps after the crossing.
The values are then summarized across runs, samples, and conditions using the same procedure as for the SB width.
This ratio lies between \numRhoMin\ and \numRhoMax\ for all \numNcond\ soft phase conditions, close to the value of \numRhoHom\ for the homogeneous sample, in which both halves are the hard phase.
From \numRhoTStart~ps after the crossing onward the ratio stays between \numRhoTLo\ and \numRhoTHi\ in every soft phase.
The slip is thus conserved across the interface.
From the moment of crossing, the soft phase takes up the full slip of the SB and spreads the slip over a wider zone (Sect.~\ref{sec:transfer}).

The resolved shear stress on the SB is $\tau = \mathbf{t}\cdot\boldsymbol{\sigma}\cdot\mathbf{n}$, where $\mathbf{t}$ and $\mathbf{n}$ are the unit vectors along and across the SB.
The stress tensor $\boldsymbol{\sigma}$ is computed from the per-atom virial stress \cite{Thompson2009} and averaged over the atoms within 15~\AA\ of the SB axis in the same segments as the widths $w$ and $w_{\rm h}$ (Fig.~\ref{fig:wdef}a).
Figure~\ref{fig:mech}b compares the resolved shear stress on the SB with the yield stress of the soft phase.
We take the stress 72~ps after the crossing, in the middle of the interval used for the slip rate.
Although $\tau_{\rm y}$ varies from \numTauTwenty\ to \numTauTwo~GPa across the deletion series, the stress on the SB stays between \numSigSoftMin\ and \numSigSoftMax~GPa, except in the 2\% phase, where it reaches \numSigSoftTwo~GPa.
At the same time, the SB in the hard phase carries a resolved shear stress of $\tau_b = \numTaub\pm\numTaubSd$~GPa, averaged over all conditions (gray stripe in Fig.~\ref{fig:mech}b).
The SB therefore carries nearly the same stress in the hard phase and in every soft phase.

The higher value in the 2\% phase comes from a slower decay after the crossing.
In the 2\% phase the stress on the SB falls from \numSigTwoEarly~GPa 24~ps after the crossing to \numSigSoftTwo~GPa at 72~ps.
In the homogeneous sample, the half $x>0$ shows a similar decay, from \numSigHomEarly\ to \numSigHomLate~GPa.
In the softer phases the stress on the SB lies between \numSigRangeLo\ and \numSigRangeHi~GPa from 24 to 72~ps.
An SB that continues into a hard or nearly hard glass thus approaches $\tau_b$ more slowly.
The yield stress of the soft phase exceeds $\tau_b$ for 2 and 3\% deleted atoms, is close to $\tau_b$ for 4 and 5\%, and lies below $\tau_b$ for 7 to 20\% (Fig.~\ref{fig:mech}b), the range in which the soft phases flow homogeneously when loaded alone.
The SB crosses the interface with the same slip and nearly the same stress.
The SB width, in contrast, is set by each phase.

\begin{figure*}[tp]
\centering
\includegraphics[width=\textwidth]{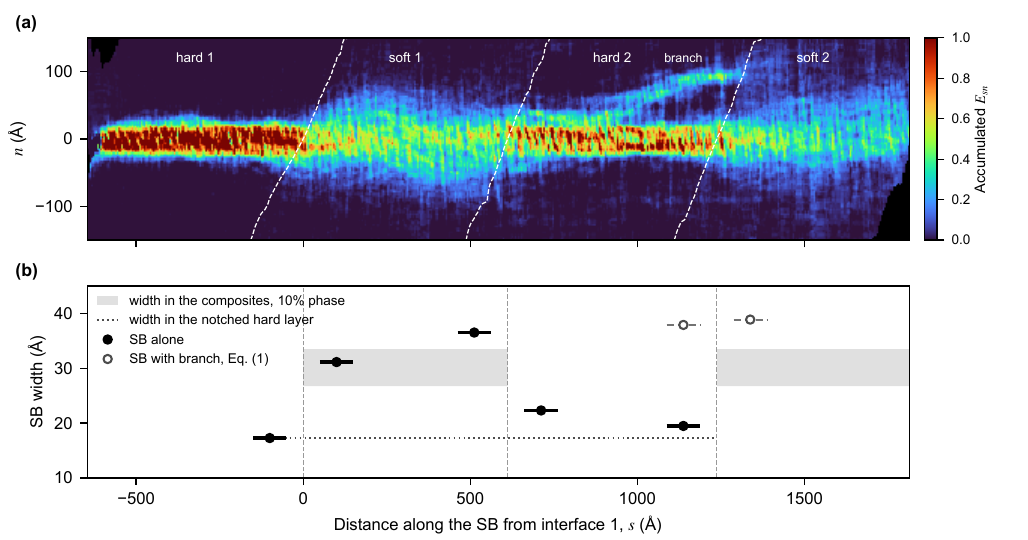}
\caption{SB in a four-layer laminate with a 10\% soft phase.
(a) Shear strain $E_{sn}$ accumulated over 400~ps, drawn in a frame that follows the SB, with $n$ across the SB stretched twofold.
Hard~1 is the notched layer.
Dashed lines mark the interfaces, and black marks the region outside the sample.
(b) SB width in segments 50 to 150~\AA\ from each interface (horizontal bars).
The gray stripe spans one standard deviation of single runs on each side of the mean width in the composites with the 10\% phase.
The dotted line extends the width of hard~1 to the end of hard~2}
\label{fig:laminate}
\end{figure*}

\subsection{Width in a four-layer laminate}\label{sec:lam}

The composites show how the SB width changes when the SB passes from a hard into a soft glass.
They do not show whether this width is set by the yield stress alone or is also influenced by the finite size of the layers or by the interface.
We therefore examine a four-layer laminate of hard and soft glass, in which the SB crosses successive hard--soft and soft--hard interfaces (Fig.~\ref{fig:laminate}).
If the width is set by the yield stress of the surrounding glass, the SB should widen in the soft glass and narrow again to the width of the hard glass after entering the second hard layer.
The laminate was simulated with the same potential, temperature, and strain rate as the composites.
It contains 12.1 million atoms in four layers, each about 480~\AA\ thick along $x$.
Its soft layers are 10\% phase.
A notch in an outer hard layer nucleates the SB, which then crosses a soft, a hard, and a second soft layer.
Because frames of this single run were stored only every 200~ps, the width is measured from the strain accumulated over 400~ps from shortly before the SB reaches the first interface (Online Resource 1, Sect.~S4 and Fig.~S2).
In the first soft layer the SB is \numLamWsoft~\AA\ wide, close to the \numWTen~\AA\ in the composites with the 10\% phase, although the layer is about twice as thick as the soft phase of the composites (Fig.~\ref{fig:laminate}b).

Just beyond the second interface, the SB in the hard layer is \numLamWhardTwo~\AA\ wide, and weaker strain runs beside it on one side.
Farther into this layer, that strain separates from the SB as a weaker branch (Fig.~\ref{fig:laminate}a).
Applied over $|n|\le100$~\AA, Eq.~(\ref{eq:width}) includes this branch and gives a width of \numLamWhardTwoFar~\AA\ in this segment.
To measure the SB alone, we cut the profile at the minimum between the SB and the branch.
Applied to the composites, the same cut leaves every width unchanged (Online Resource 1, Sect.~S4 and Table~S2).
The SB alone is \numLamWhardTwoMain~\AA\ wide, \numLamRatioMain\ times the \numLamWhardOne~\AA\ of the notched hard layer.
For single runs of the homogeneous sample, the ratio of the widths beyond and before $x=0$ is \numLamNullV\,$\pm$\,\numLamNullVSd\ (mean and standard deviation over \numLamNullN\ runs).
The SB in the second hard layer therefore returns to the width of the hard glass within this variation.
In the second soft layer the branch partly overlaps the SB, and the width of the SB alone cannot be separated reliably.
The width is thus set by the glass in which the SB runs, both when the SB passes into a soft glass and when it returns into a hard one.

\section{Discussion}\label{sec:discussion}

\subsection{A continuum picture of width selection}\label{sec:picture}

The results establish five features of the SB in the soft phase.
First, the SB carries the same slip as the SB in the hard phase (Fig.~\ref{fig:mech}a).
Second, the resolved shear stress on the SB stays close to $\tau_b$ for soft phases whose yield stress spans \numTauTwenty--\numTauTwo~GPa (Fig.~\ref{fig:mech}b).
Third, the SB is wider in the soft phase than in the hard phase and keeps a stable width as slip accumulates (Figs.~\ref{fig:maps} and \ref{fig:law}b).
Fourth, the width does not depend on the strain rate or the sample thickness.
In the 10\% phase it is \numWTen~\AA\ at the standard rate and thickness, \numWTenRate~\AA\ at a fourfold strain rate, and \numWTenThick~\AA\ at a doubled thickness, within the variation of about \numSDbetween~\AA\ between samples (Sect.~\ref{sec:law}).
Fifth, across the soft phases, the stable width scales inversely with $\tau_{\rm y}$ (Fig.~\ref{fig:law}a).

The second feature agrees with the established picture of the material inside a fully formed, mature SB as a flowing state that is independent of the initial glass \cite{Shi2007,Cao2009,Barbot2020,Zhong2016,Yang2022}.
We refer to this flowing state as the SB state.
In the composite the same SB state extends through both phases and carries the stress $\tau_b$.

For a straight SB in steady state, in which all fields depend on $n$ alone, force balance along $s$ gives $\mathrm{d}\tau_{sn}/\mathrm{d}n = 0$, a resolved shear stress $\tau_{sn}$ uniform across the SB.
A local flow law, such as the free-volume model \cite{Spaepen1977} or STZ theory \cite{Falk1998}, gives the strain rate at each $n$ from the uniform stress and the state of the glass there.
If the local flow law depends only on stress, strain, and strain rate, a softening glass tends to localize into an SB of vanishing width, which in a numerical calculation is only one grid spacing wide \cite{Bazant1985,deBorst1993}.
A finite SB width therefore requires an intrinsic length scale or a nonlocal mechanism.
Each model of SB width in Sect.~\ref{sec:intro} introduces one, such as the diffusion length of the effective temperature in STZ theory \cite{Manning2007}.

Within the conditions tested, the stable width depends neither on the strain rate and the sample thickness (fourth feature) nor on the accumulated slip (third feature).
These variables therefore drop out of the analysis.
The soft phase affects the width through its yield stress $\tau_{\rm y}$ alone, as the annealed phase (Sect.~\ref{sec:law}) and the comparison with the shear modulus (Sect.~\ref{sec:earlier}) indicate.
The SB state is the same in all samples and provides a characteristic stress $\tau_b$ and a characteristic length $\ell_0$, for example the width of the SB in the hard phase.
Dimensional analysis then expresses the width as a function of one variable,
\begin{equation}
w = \ell_0\,\Phi\!\left(\tau_{\rm y}/\tau_b\right).
\label{eq:scaling}
\end{equation}
Equation~(\ref{eq:scaling}) uses only the measurements and dimensional analysis.

\begin{figure}[t]
\centering
\includegraphics[width=\columnwidth]{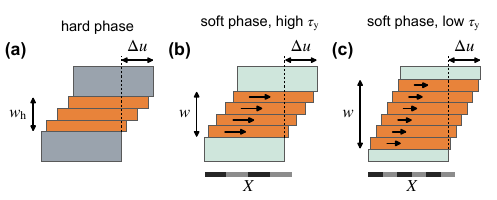}
\caption{Continuum picture of width selection, as cross sections through the SB in the hard phase (a) and in a soft phase with a high (b) and a low (c) yield stress.
The SB carries the same slip $\Delta u$ in all phases.
Arrows mark the share of the load taken up by each slice of the soft phase parallel to the SB.
Bars mark the load $X$ imposed by the SB, divided into the shares of the slices.
The number of slices is schematic}
\label{fig:picture}
\end{figure}

Determining $\Phi$ requires three assumptions.
First, the load $X$ that the SB exerts on the surrounding glass, per unit length of SB, is set by the SB state alone (bars in Fig.~\ref{fig:picture}b,c).
Dimensional analysis then gives $X = c\,\tau_b\,\ell_0$, a force per unit length, where $c$ is a number of order one, the same in every sample.
Second, the load that the soft phase can accommodate by flowing is additive over the width and proportional to the yield stress (arrows in Fig.~\ref{fig:picture}b,c).
A strip of soft phase of width $w$ then accommodates at most $k\,\tau_{\rm y}\,w$, where $k$ is a geometric factor.
Third, localization in the soft phase confines the SB to the smallest width that still accommodates the load, which gives
\begin{equation}
k\,\tau_{\rm y}\,w = X \quad\Rightarrow\quad w\,\tau_{\rm y} = \frac{c}{k}\,\tau_b\,\ell_0 = C .
\label{eq:balance}
\end{equation}
Equation~(\ref{eq:balance}) corresponds to $\Phi = (c/k)\,\tau_b/\tau_{\rm y}$.
The same SB state in all samples (Fig.~\ref{fig:mech}b) supports the first assumption.
The inverse scaling of Fig.~\ref{fig:law}a tests the second and third assumptions together.
This derivation gives the form of Eq.~(\ref{eq:balance}) and leaves the value of $C$ to the measurement.
The microscopic origin of the load $X$ remains open.
Here $\tau_{\rm y}$ appears in the derivation as the resistance of the soft phase to plastic flow, a material property distinct from the local stress in the SB, which Fig.~\ref{fig:mech}b shows to be nearly the same in all samples.
A soft phase of lower yield stress accommodates less load per unit width and therefore needs a wider SB to take up the same load $X$ (Fig.~\ref{fig:picture}b,c).
For $C = \numC$~\AA$\cdot$GPa and $\tau_b = \numTaub$~GPa the length $C/\tau_b$ is \numCtaub~\AA, within a factor of two of the mean width of the SB in the hard phase over all composite samples, \numWhAll~\AA, which offers a consistency check of the picture.

\subsection{Relation to earlier work and implications for design}\label{sec:earlier}

The present simulations turn the earlier observations of wider SBs in rejuvenated, less annealed, and dual-phase glasses \cite{Kosiba2019,Richard2024,Sopu2020} into a quantitative relation, $w\,\tau_{\rm y} = C$.
This relation holds across preparation routes.
The annealed 10\% phase and the 5\% phase, for example, have nearly the same yield stress but differ in potential energy and deleted fraction (Fig.~\ref{fig:model}c), and their SBs are nearly equally wide.
The SB width is therefore governed by the yield stress of the soft phase.
This agrees with the finding that in well-annealed model glasses the local yield stress predicts where plastic rearrangements occur more reliably than structural indicators \cite{Barbot2018,Richard2020}.

Across metallic glasses the yield stress scales with the shear modulus \cite{Johnson2005}.
The present soft phases separate the two properties (Fig.~\ref{fig:model}d).
From 2 to 20\% deleted atoms the shear modulus $G$ falls by a factor of \numGfac, compared with \numTauFac\ for $\tau_{\rm y}$.
Over the same range, the SB width grows by a factor of \numWfac, matching the change in the yield stress.
Accordingly, $w\,G$ varies by \numWGcv\% over the \numNcond\ conditions, compared with \numCcv\% for $w\,\tau_{\rm y}$.
Annealing leaves the shear modulus of the 10\% phase unchanged but raises the yield stress to the value of the 5\% phase (Fig.~\ref{fig:model}d).
The SB width therefore decreases from \numWTen\ to \numWTenAnn~\AA, close to the \numWFive~\AA\ of the 5\% phase.

Models of SB width address an SB that nucleates and grows within a single glass (Sect.~\ref{sec:intro}).
Several of these models predict that the width increases without bound as the initial state of the glass approaches the flowing state of the SB \cite{Manning2007,Henann2013}.
This divergence occurs near the transition from brittle to ductile yielding \cite{Ozawa2018}.
Accordingly, Peng et al.\ found that a dual-phase glass deforms homogeneously when the yield stress of the glass lies below the stress required for a mature SB \cite{Peng2019}.
The present soft phases follow the same rule when loaded alone.
Those with 7\% or more deleted atoms, whose yield stress lies below $\tau_b$, flow homogeneously over the whole test (Fig.~\ref{fig:model}b).
In the present composites the notch nucleates the SB in the hard phase (Sect.~\ref{sec:methods}).
The SB carries the full slip across the interface into the soft phase (Sect.~\ref{sec:stress}).
The SB is thus already mature in the hard phase, whereas the soft phase has not yet localized.
The incoming SB imposes the localization on the soft phase.
The width then follows from the load that the soft phase takes up (Eq.~\ref{eq:balance}) and varies smoothly from soft phases with $\tau_{\rm y}$ above $\tau_b$ to those with $\tau_{\rm y}$ below $\tau_b$ (Figs.~\ref{fig:law}a and \ref{fig:mech}b).

The rate-dependent widths of several models \cite{Varnik2003,Manning2009,Bocquet2009,Deng2025} likewise refer to SBs within a single glass.
In contrast, the width of the transmitted SB does not depend on the strain rate over the fourfold range tested (Sect.~\ref{sec:law}).
Unlike an SB that forms within a single glass and thickens as slip accumulates \cite{Homer2014,Yao2016,AlixWilliams2018}, the transmitted SB keeps a constant width from about 100~ps after the crossing to the end of the runs while slip keeps accumulating (Fig.~\ref{fig:law}b).

The soft phase receives the full slip of the SB (Fig.~\ref{fig:mech}a).
The shear strain in the SB of the soft phase scales as the slip divided by the width and is therefore proportional to $\tau_{\rm y}$ (Fig.~\ref{fig:picture}b,c).
A soft phase of lower yield stress spreads the slip over a wider zone at a lower local strain.
Equation~(\ref{eq:balance}) turns the yield stress of the soft phase, a quantity accessible from single-phase tests, into a potential design parameter for the spreading of SBs in designed heterogeneous glasses \cite{Scudino2011,Scudino2018,Kosiba2019,Sopu2020}.
The relation also suggests an experimental test in dual-phase and gradient glasses.
In gradient glasses, structural variations deflect the propagation of SBs \cite{Tang2022}.
If an SB crosses between two regions that both follow $w\,\tau_{\rm y} = C$, the ratio of its widths in the two regions equals the inverse ratio of their yield stresses, independent of $C$.
Transmission electron microscopy resolves the SB width \cite{Zhang2006}, and nanoindentation gives the hardness of each region, which scales with the yield stress \cite{Schuh2007}.

\section{Conclusions}\label{sec:conclusions}

Molecular dynamics simulations of Cu$_{64}$Zr$_{36}$ composites show that the yield stress of the glass surrounding an SB is a key parameter governing its width.
After crossing from the hard phase into the soft phase, a mature SB first spreads into a diffuse, relatively wide zone.
The strain then concentrates into a single SB with a width that varies approximately inversely with the yield stress of the soft phase measured in single-phase tension.
In the present composites this localization occurs even in soft phases that flow homogeneously when loaded alone, because the incoming SB imposes it.
The relation holds across the tested preparation routes, strain rates, and sample thicknesses.
After annealing, a soft phase has the same shear modulus but a higher yield stress, and its SB is as narrow as in an as-deleted phase with that yield stress.
A larger four-layer laminate shows the same width in its first soft layer as the composites with the same 10\% phase.
In the second hard layer, some strain initially adjacent to the SB separates from it and develops into a weaker branch, and the SB returns close to the width in the notched hard layer.
The SB carries the same slip and nearly the same resolved shear stress on both sides of the interface, despite the differences in the yield stress of the surrounding glass.
In a continuum picture, the SB exerts a load per unit length that is set by the SB state and is the same in all samples.
The soft phase takes up this load by flowing over the smallest width that its yield stress allows.
This picture offers a possible explanation for the inverse scaling, while the microscopic origin of the load remains open.
These findings identify the yield stress of the surrounding glass as a potential parameter for controlling the width of SBs in metallic glass composites.

\backmatter

\bmhead{Supplementary information}
The file Online Resource 1 describes the fitting of the SB axis and the crossing time (Sect.~S1), the offset between the axis and the center of the SB (Sect.~S2), the results with the width measured about the axis (Sect.~S3), and the analysis of the four-layer laminate (Sect.~S4).

\section*{Statements and Declarations}

\bmhead{Funding}
This work was supported by the National Natural Science Foundation of China (Grant No.\ 12302082), the Mid-to-Long-Term Visiting Scholar Program of Henan Academy of Sciences (Grant No.\ 20262617001), and the Henan Academy of Sciences Scientific and Technological Research Project (Grant No.\ 242217018).
This research was funded in whole or in part by the Austrian Science Fund (FWF) [10.55776/PAT6731223]. For open access purposes, the author has applied a CC BY public copyright license to any author accepted manuscript version arising from this submission. The funders played no role in study design, data collection, analysis and interpretation of data, or the writing of this manuscript.

\bmhead{Competing interests}
The authors declare no competing interests.

\bmhead{Data availability}
The Zenodo archive \url{https://doi.org/10.5281/zenodo.25241975} contains the LAMMPS input files, the processed data, including the displacement-gradient grids of the four-layer laminate, and the analysis scripts that produce every figure and table in this paper and in Online Resource 1.
The full molecular dynamics trajectories are large and are available from the corresponding authors on request.

\bmhead{Declaration of generative AI and AI-assisted technologies}
During the preparation of this work the authors used Claude Opus 5.5 and 5.6 (Anthropic), through Claude Code, to assist with programming and running the analysis scripts, searching the literature, and preparing and editing the text.
The authors designed the study, directed the analysis, interpreted the results, and take full responsibility for the content of the manuscript.

\bmhead{Author contributions}
\textbf{Rong-Hao Shi:} Conceptualization, Methodology, Software, Formal analysis, Investigation, Data curation, Visualization, Writing -- original draft, Funding acquisition.
\textbf{J\"{u}rgen Eckert:} Writing -- review \& editing, Supervision.
\textbf{Daniel \c{S}opu:} Conceptualization, Methodology, Software, Formal analysis, Investigation, Resources, Writing -- review \& editing, Supervision, Funding acquisition.

\end{document}